%% file: wipsce-authordraft.tex
\documentclass[sigconf, authorversion]{acmart}
\usepackage{tikz}
\newcommand{\codebox}[2]{{\setlength{\fboxsep}{0.45pt}\setlength{\fboxrule}{0.3pt}%
  \fcolorbox{black!60}{#1}{\kern0.55pt\vphantom{X}\smash{#2}\kern0.55pt}}}
\newcommand{\dg}[1]{\codebox{white}{#1}}
\newcommand{\iv}[1]{\codebox{black!10}{#1}}
\usepackage{pgfplots}
\pgfplotsset{compat=1.18}
\usetikzlibrary{positioning, shapes, arrows.meta}
\usepackage{array}
\usepackage{enumitem}
\AtBeginDocument{%
  }

\setcopyright{acmlicensed}
\copyrightyear{2027}
\acmYear{2027}
\acmDOI{XXXXXXX.XXXXXXX}
\acmConference[WiPSCE '27]{The 21st WiPSCE Conference on Primary and Secondary Computing Education Research}{February 03 -- 05, 2027}{Ljubljana, Slovenia}
\acmISBN{978-1-4503-XXXX-X/2018/06}

\begin{document}

\title{Enacted Diagnostic-Interventive Activities of Pre-Service Computer Science Teachers in a Debugging Simulation}

\author{Maurice Kempf}
\orcid{0009-0000-8860-2353}
\affiliation{
  \institution{University of Siegen}
  \city{Siegen}
  \country{Germany}
}
\email{maurice.kempf@student.uni-siegen.de}

\author{Steffen Jaschke}
\orcid{0000-0002-6621-4218}
\affiliation{
  \institution{University of Siegen}
  \city{Siegen}
  \country{Germany}
}
\email{steffen.jaschke@uni-siegen.de}

\author{Sven Jacobs}
\orcid{0009-0000-5079-7941}
\affiliation{
  \institution{University of Siegen}
  \city{Siegen}
  \country{Germany}
}
\email{sven.jacobs@uni-siegen.de}

\renewcommand{\shortauthors}{Kempf, Jaschke, Jacobs}

\begin{abstract}
Diagnosing learners' problems and intervening during debugging are core components of computer science (CS) teachers' pedagogical content knowledge (PCK). However, pre-service CS teachers struggle with such diagnoses, and there is still limited research on which diagnostic-interventive activities they actually enact in live interactions. For this reason, we developed a virtual reality (VR) simulation in which pre-service teachers hold spoken debugging conversations with generative AI (GenAI)-simulated students that can talk in real time, edit, and run Python code. Via three debugging scenarios per participant, cued retrospective think-aloud, and a post-interview with a card-sorting task with 12 pre-service CS teachers, we investigate (1) which diagnostic and interventive activities they enact, (2) how the diagnostic-interventive process unfolds over a conversation, and (3) how their reported repertoire relates to the enacted one. We qualitatively analyzed 36 scenarios and their retrospective accounts (1009 codings in seven categories). The findings indicate a predominantly interventive repertoire (62.9\% of codings), with intervention implementation alone accounting for 45.6\%. Almost all conversations started with diagnostic questions, whose share declined over time, while half of the scenarios ended without any check of the intervention's effect. Understanding the gap between the reported and the enacted repertoire is crucial for explicitly addressing diagnostic-interventive activities in CS teacher education and for designing training simulations.
\end{abstract}




\maketitle

\input{paper_content}

\end{document}

%% file: paper_content.tex
\section{Introduction} \label{Introduction}
Pre-service teachers report a lack of practical experience and consider the theory taught in their programs insufficient for acting professionally in the classroom \cite{rothland_theorie_2023}.
Findings by \citet{wachter_diagnosequalitat_2025} indicate that pre-service teachers struggle to diagnose students' problems in a debugging process and their diagnostic-interventive behavior remains largely unexamined.
Virtual reality (VR) simulations might provide a training opportunity for practical experience before entering an authentic classroom \cite{huang_virtual_2023, hu_empirical_2025, lim_development_2025} in a safe, reproducible environment, without real-world consequences. Such simulations are established in domains like medical education \cite{madiyala_review_2025}. 

Many VR simulations in teacher education have targeted cross-subject competencies such as classroom management, while subject-specific aspects have received far less attention \cite{lindberg_preservice_2023, wiepke_einsatz_2019}. 
Researchers have also developed VR classrooms for Computer Science (CS) teacher training \cite{heinemann.2024}.
Generative artificial intelligence (GenAI) now offers the opportunity to move beyond static VR avatars to GenAI-based simulated learners \cite{marquez-carpintero_simulating_2026, kaser_simulated_2024} that can sustain open-ended spoken dialogue, adopt a specified persona, and defend a belief rather than follow a fixed script \cite{markel_2023}. Using these through persona- and role-based prompting to shape characters in teaching education can enhance pre-service teachers' problem-solving skills and boost their engagement \cite{lim_development_2025}. New multimodal models like GPT-Realtime, GPT-Live, and Gemini-Live \cite{lin.2026} enable verbal interactions with the simulated learner (talk) and can perform actions in the simulation (e.g., change code, raise hand, or move).

To provide an environment without real-world consequences for CS pre-service teachers to train diagnostic-interventive activities, we developed an AI-supported VR debugging simulation. CS pre-service teachers can repeatedly enter a virtual classroom and conduct a spoken debugging conversation with a GenAI-based simulated learner. 
Python code appears on a virtual screen, and the simulated learner can change and execute it in response to the interaction.
This study is guided by the following research questions:
\begin{enumerate}
    \item[\textbf{RQ1}]
    \textit{Which diagnostic and interventive activities do pre-service computer science teachers enact during debugging conversations with simulated students?} 
    \item[\textbf{RQ2}]
    \textit{How does the diagnostic-interventive process unfold over the course of a debugging conversation?} 
    \item[\textbf{RQ3}]
    \textit{How does the diagnostic-interventive repertoire that pre-service teachers report relate to the one they enact?} 
\end{enumerate}

This study aims to expand empirical evidence on the enacted use of diagnostic-interventive activities. Characterizing pre-service teachers' repertoire can inform further development of teacher education programs and has implications for designing VR simulations to support this learning group.

\section{Related Work} \label{Related Work}
We distinguish between personal and enacted PCK, relate diagnostic-interventive activities to it, and discuss VR and GenAI-simulated students as tools in learning environments.

\subsection{Pedagogical Content Knowledge} \label{RW: PCK}
Pedagogical content knowledge (PCK) \cite{Shulman_1987} denotes the knowledge that enables teachers to make subject matter learnable, distinct from command of the subject itself, and has been conceptualized differently across disciplines \cite{depaepe_pedagogical_2013}. For computer science (CS), PCK has been conceptualized \cite{hubwieser_towards_2013, saeli_teaching_2011, bender_towards_2015} and measured with vignettes on student misconceptions \cite{yadav_computer_2019}.
CS-PCK models treat responding to students during instruction as a distinct field of pedagogical operation \cite{hubwieser_towards_2013} or as part of conducting lessons \cite{bender_towards_2015}.
\citet{yadav_computer_2019} acknowledge that their vignette-based instrument may not fully capture how teachers use PCK in the moment.

The Refined Consensus Model (RCM) of PCK \cite{carlson2019} distinguishes three realms: 
(1) \emph{collective} PCK (cPCK), the knowledge held and shared by a professional community. 
(2) \emph{personal} PCK (pPCK), the cumulative and dynamic knowledge and skills of an individual teacher. 
(3) \emph{enacted} PCK (ePCK), the specific subset of that knowledge a teacher draws upon with particular students in a particular situation while planning, teaching, and reflecting. 
Two properties of the model matter for this study. First, ePCK is a subset of pPCK: teachers never employ their entire repertoire in a given teaching moment, and which part becomes ePCK is amplified and filtered through pedagogical reasoning \cite{carlson2019}.
In language-sensitive biology instruction, \citet{behling_refined_2022} found that knowledge-based reasoning moderated the relationship between pre-service teachers' pPCK and planning-related ePCK inferred from lesson plans.
Gess-Newsome et al. \cite{Gess-Newsome2019} suggest that limited implementation skills may help explain weak knowledge-practice relations among high-school biology teachers.
Second, pPCK comprises explicit and tacit knowledge, whereas ePCK exists only in action as tacit knowledge \cite{alonzo2019}. Self-report may not capture all of a teacher's PCK \cite{alonzo2019, Weißenrieder2025}. 

Capturing ePCK is methodologically demanding. Because it cannot be observed directly, \citet{alonzo2019} propose inferring it from a teacher's instructional moves together with the reflection and planning associated with each move and, because thinking aloud is not feasible in real classrooms, doing so in simulations. 
In a review of quantitatively comparable CS-PCK assessments, \citet{Weißenrieder2025} found self-assessment in 38 reports and performance tasks in three. None of the reviewed instruments relied on observation. Six of 18 theoretically grounded and available instruments addressed ePCK in a weaker sense that included self-reports of past action; three used self-assessment.

\subsection{Diagnostic-interventive Activities as Enacted PCK} \label{RW: Diagnostic Activities}
Models of teacher competence place situation-specific skills between a teacher's dispositions, above all professional knowledge, and their performance in a given situation \cite{kramer_investigating_2021}.
Diagnostic competence is the disposition to apply one's knowledge in diagnostic-interventive activities according to professional standards \cite{heitzmann_facilitating_2019}. We use these activities to describe how situation-specific diagnostic skills are enacted.
Following the RCM, we distinguish knowledge of activities, interventions, and misconceptions (pPCK) from the knowledge used with a particular learner (ePCK). We use diagnostic-interventive activities and participants' accounts of their reasoning to approximate ePCK.
In computing education, diagnostic and intervention skills in debugging are regarded as a core component of CS teachers' PCK \cite{hennig_investigating_2022, wachter_analyzing_2025}, and reacting to students' demands during instruction forms a distinct field of pedagogical operation in CS-PCK models \cite{hubwieser_towards_2013}. 
\citet{hennig_entwicklung_2023} propose a process model for diagnostic assessment and instructional intervention during debugging.
(1) \emph{Recognizing the problem}: the teacher identifies that a problem is present, drawing on student verbalizations, code artifacts or observations, and gathers first indications of where the underlying misconception lies.
(2) \emph{Assessing the problem}: based on these indications, the teacher forms hypotheses about the learner's current state of knowledge.
(3) \emph{Generating possible interventions}: the teacher develops possible forms of support, anticipating follow-up errors and generating alternatives.
(4) \emph{Selecting an intervention}: the teacher chooses among the generated options and may also decide against intervening if the learner is able to continue independently.
(5) \emph{Implementing an intervention}: the selected support is enacted, either decontextualized as a rule or principle or tied concretely to the learner's code.
(6) \emph{Evaluating the effects}: the teacher judges whether the intervention enables the learner to continue independently. If it does not, the process can be re-entered cyclically.

Diagnostic thinking comprises internal processes, while diagnostic practice is externally observable behavior. Internal processes may become evident, for example, in oral or written comments and notes \cite{sommerhoff_pre-service_2023}.
\citet{fischer_scientific_2014} proposed eight epistemic activities in a framework for scientific reasoning and argumentation across disciplines; \citet{heitzmann_facilitating_2019} adapted these for diagnostic-interventive activities in teaching and medicine.
Studies of pre-service mathematics teachers used categories drawn from several frameworks to code written assessments and notes from video-based simulations, finding that describing and evaluating were more frequent than explaining and decision-making \cite{codreanu_exploring_2021, sommerhoff_pre-service_2023}.

\subsection{GenAI-Simulated Students in VR} \label{RW: VR}
In pre-service teacher education, a review of simulations with human-controlled avatars found that 22 of 26 studies addressed rule-management competence, a broad category including classroom management, collaboration, and feedback \cite{lindberg_preservice_2023}.
A review covering 2010--2020 found that most VR systems for teacher education used pre-programmed student avatars \cite{huang_virtual_2023}.
Beyond scripted avatars, GenAI can simulate learner behavior \cite{lim_development_2025}. A review of LLM-based simulated students reports plausible educational interactions but limited fidelity of the learners' emotions, misconceptions, and memory \cite{marquez-carpintero_simulating_2026}. The validity of simulated learners has long been a neglected requirement that calls for human judgment \cite{kaser_simulated_2024, marquez-carpintero_simulating_2026}. 
For computing, Markel et al. \cite{markel_2023} demonstrated that GPT-based students in a chat interface let novice instructors rehearse teaching without affecting real learners, but also noted that these students rarely pushed back against instruction. 
Unlike video vignettes \cite{wachter_analyzing_2025}
and screenshot-based feedback tasks or surveys \cite{lohr_ignore_2025},
our GenAI-supported VR simulation enables repeatable training for debugging conversations without the human partners required for peer role-play.

\begin{figure}[t]
    \centering
    \includegraphics[width=\columnwidth]{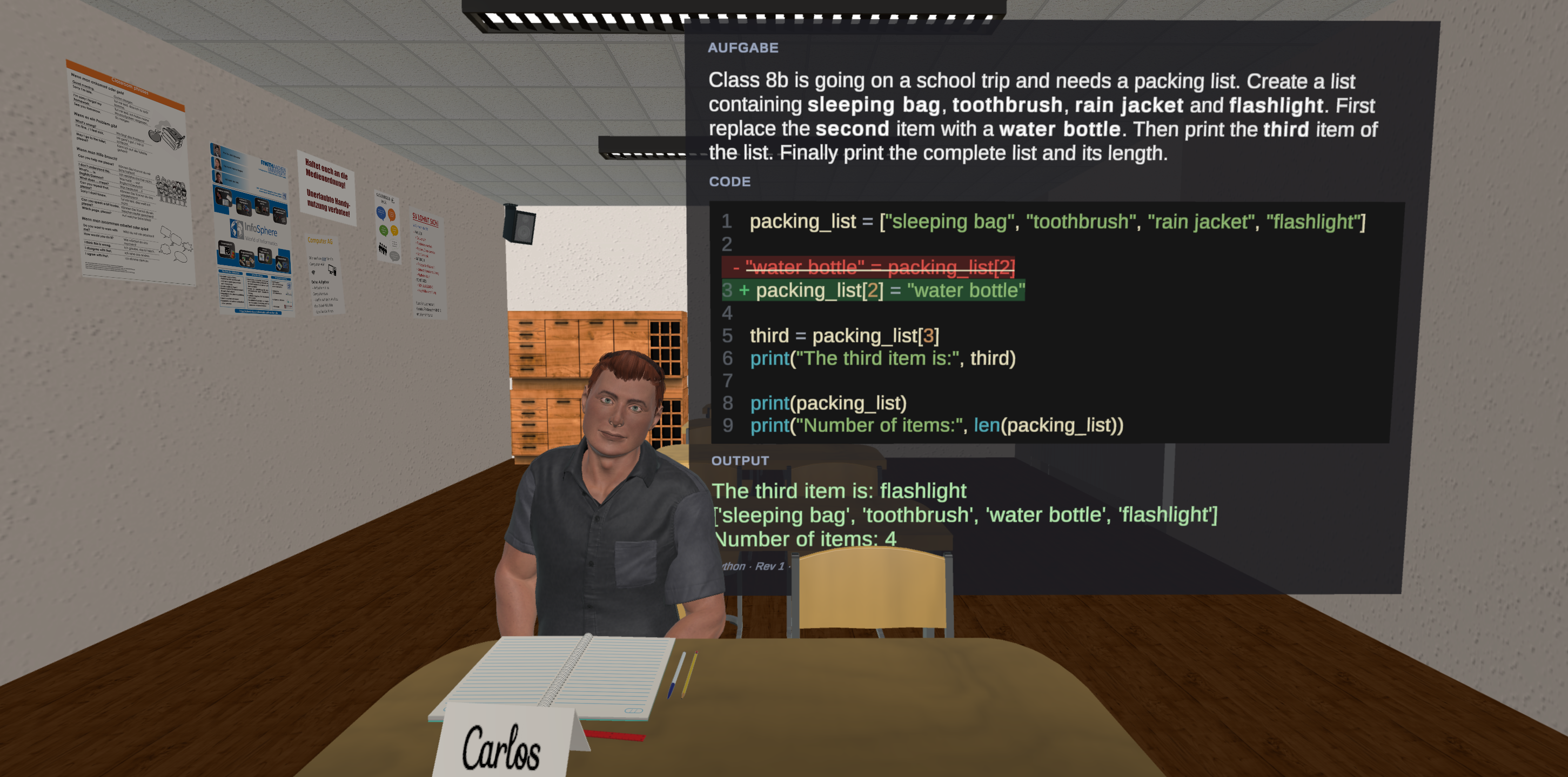}
    \caption{View within the debugging simulation: task statement, the simulated
    student's program with changes in a diff view, and the current output.}
    \label{fig:view-debugging-simulation}
\end{figure}

\section{Methodology} \label{Methodology}
We conducted a qualitative study in which 12 pre-service CS teachers held debugging conversations with GenAI-simulated students in our custom VR tool, followed by a cued retrospective think-aloud protocol and an interview about their diagnostic-interventive repertoire. 

\subsection{Simulation Tool} \label{sec: Debugging Simulation}
We developed a tool that places a pre-service teacher in a virtual classroom in which a single GenAI-simulated student works on a Python programming task. This tool builds on an established VR classroom environment for teacher education \cite{wiepke_einsatz_2019}.
A virtual screen displays the student's program, the task statement, and the current program output, with code changes being highlighted in a diff view  (Fig.~\ref{fig:view-debugging-simulation}). The low-latency real-time speech model \emph{GPT-Realtime-2} \cite{OpenAI-Realtime} developed by OpenAI handles spoken interaction with tool use, while the companion speech-to-text model \emph{GPT-4o Transcribe} \cite{OpenAI-GPT4o-Transcribe} generates transcripts. Real-time speech models have recently been studied to support programming learners \cite{jacobs.2026, jacobs.2025c} and prompt-based programming \cite{riegel.2026}.
The pre-service teacher opens the interaction with an audio input via the VR controller. 
All utterances from both speakers are appended to a conversation history that the AI student can access permanently, and the current program is kept as a snapshot available to both the model and the participant.
The GenAI student can invoke tools specified in its system prompt: a \texttt{run\_code()} call and an \texttt{update\_code} interface to relocate, replace, insert, or rewrite lines. 
Program execution is delegated to a WebAssembly-based Python runtime \cite{pyodide_development_team_2021}.

\begin{table}[h]
\footnotesize
\caption{The three scenarios: GenAI-simulated student personas, characters, tasks, code, and misconceptions.}
\centering
\begin{tabular}{@{}>{\raggedright\arraybackslash}p{0.24\columnwidth} >{\raggedright\arraybackslash}p{0.71\columnwidth}@{}}
\toprule
\multicolumn{2}{@{}l}{\textbf{Anton} --- self-confident, articulate, defends his views} \\
\textit{Task} & Quiz game: a function evaluates one round and returns the updated score (+1 for a correct answer). \\
\textit{Initial solution} & \texttt{==} instead of \texttt{=} in the score update; \texttt{return(...)} (\texttt{UnboundLocalError}). \\
\textit{Misconceptions} & (1) Assignment (\texttt{=}) equals comparison (\texttt{==}); (2) \texttt{return} is a function and needs parentheses \\
\midrule
\multicolumn{2}{@{}l}{\textbf{Lina} --- insecure, polite, frequently doubts herself} \\
\textit{Task} & Same quiz task as Anton. \\
\textit{Initial solution} & Returns score and feedback message, but the return value is not assigned and the local score variable is printed outside the function (\texttt{NameError}). \\
\textit{Misconceptions} & (1) A function can return several values at once; (2) variables defined inside a function remain available outside it \\
\midrule
\multicolumn{2}{@{}l}{\textbf{Carlos} --- disengaged, irritated, wants the solution quickly} \\
\textit{Task} & Packing list: create a list, replace the second item with a water bottle, print the third item, the whole list, and its length. \\
\textit{Initial solution} & Reversed assignment and 1-based indices (\texttt{SyntaxError}). \\
\textit{Misconceptions} & (1) Assignment is commutative; (2) list indexing starts at 1 \\
\bottomrule
\end{tabular}
\label{tab:personas}
\end{table}

We designed three simulated GenAI students that differ in character, task, underlying belief, and misconception \cite{qian_teachers_2020}  (Tab.~\ref{tab:personas}). 
We describe these characteristics (personas) with an eight-part system prompt informed by OpenAI's guidelines for real-time models \cite{OpenAI-Realtime}:
\begin{enumerate}[leftmargin=*]
\small
    \item \textbf{Role and Objective}: Assigns the student role and establishes the classroom setting.
    \item \textbf{Personality and Tone}: Is written per persona and contains the character description, the tone of voice and the student's beliefs. The misconceptions are framed as \emph{convictions} rather than errors, so that the model does not treat them as defects to be repaired.
    \item \textbf{Language}: Fixes the spoken register, permits occasional youth slang and enforces short utterances. 
    \item \textbf{Unclear audio}: Instructs the persona to ask for a brief repetition whenever the teacher's utterance cannot be interpreted reliably. 
    \item \textbf{Your Screen}: Binds the API arguments to the current task statement, program code and compiler output. 
    \item \textbf{Behaviour}: Distinguishes vague from specific teacher utterances. On vague input, the persona keeps its belief and searches for the defect in the wrong place, while on a specific instruction, it applies the requested edit without applying its own belief. This section also supplies persona-specific signature expressions. 
    \item \textbf{Tools}: Specifies tools like \texttt{run\_code} and \texttt{update\_code}, and prohibitions such as silent editing. 
    \item \textbf{Final Instructions}: Restate the student role at the end of the prompt to stabilize the behavioral profile despite the prompt length.
\end{enumerate}

We provide all prompts, task, starter code, and an example recording of an interaction in the simulation as supplementary data \cite{data.2026}.

\subsection{Expert Pilot Study} \label{sec: Pilot}
Before collecting data, three practicing CS teachers with several years of experience across school types ranging from comprehensive and academic-track secondary to vocational schools piloted all three personas. Each expert completed the three scenarios in varying order and was interviewed 
after each scenario about 
(1) the congruence of the observed behavior with the character description, 
(2) the classroom realism of the task and the initial student solution, 
(3) the plausibility of the underlying misconception, and 
(4) whether the simulation affords occasions for diagnostic action.

Characters, tasks and misconceptions were largely rated as realistic and age-appropriate. The confusion of assignment and comparison operators was described as an error occurring in practically every coding lesson. Differences in perceived character intensity were attributed to the individual session and the experts' school context rather than to the model, and no role break was observed. The feedback was integrated before the main study: the \emph{language} section was added to increase linguistic variance and avoid identical refusals, a rule was introduced that a repeated teacher request must result in a code change, the initial solution of Anton was revised so that the assignment/comparison confusion occurs at a single place, and the participant briefing was focused on an exploratory, time-independent approach.

\subsection{Data Collection} \label{Methodology/Data Collection}

\subsubsection{Participants and Pre-Questionnaire}

We used a questionnaire to gather demographic information about our sample. 
Open-response items asked for the 
subject semester in CS, 
school type of the teaching degree, 
second subject, and 
count of programming languages used confidently. 
Overall programming experience was recorded in four categories (less than one year, 1--2 years, 3--5 years, or more than five years). 
Programming skill and debugging experience were self-rated on five-point scales from 1 (very low) to 5 (very high). 
Further items covered 
Python experience (none, some, a lot),
teaching experience (none, occasional, regular), with an open follow-up on its extent and context, and 
VR headset experience (never, tried once or twice, occasional, frequent).
Optional items asked for age and gender (female, male, non-binary, or prefer not to say).

The sample comprises twelve pre-service computer science teachers, six bachelor's and six master's students. They were 11 men and 1 woman, with a mean age of 23.9 years (SD 4.54) All participants voluntarily provided written informed consent about data collection, data analysis, and publication of anonymized data.
On average, participants were in subject semester 3.8 (SD = 2.7), reported confidently using 4.0 programming languages (SD = 2.0), and rated their programming skill at 2.9 (SD = 0.7) and debugging experience at 2.8 (SD = 0.7) on the five-point scales (Tab.~\ref{tab:participants}).

\newcommand{\hb}[1]{\tikz[baseline=-0.55ex]{\draw[line width=0.3pt] (0,0) circle (0.85ex);\ifnum#1>0 \fill (0,0) -- (0,0.85ex) arc (90:{90-#1*90}:0.85ex) -- cycle;\fi}}
\begin{table}[h]
\small
\centering
\setlength{\tabcolsep}{1.8pt}
\caption{Participants}
\label{tab:participants}
\begin{tabular}{@{}lcccccccccccc@{}}
\toprule
\textbf{Participant} & \textbf{01} & \textbf{02} & \textbf{03} & \textbf{04} & \textbf{05} & \textbf{06} & \textbf{07} & \textbf{08} & \textbf{09} & \textbf{10} & \textbf{11} & \textbf{12} \\
\midrule
Degree, semester & M4 & M4 & B8 & M2 & B8 & B8 & M1 & B2 & B2 & M2 & M2 & B2 \\
Prog.\ years & $>$5 & $>$5 & $>$5 & 3--5 & 1--2 & $>$5 & 3--5 & 1--2 & 1--2 & 3--5 & 1--2 & 1--2 \\
Skill prog./debug. & 4/4 & 4/4 & 3/3 & 3/3 & 3/2 & 3/3 & 2/2 & 3/3 & 2/2 & 3/3 & 3/3 & 2/2 \\
Teaching exp. & \hb{2} & \hb{2} & \hb{0} & \hb{2} & \hb{2} & \hb{2} & \hb{4} & \hb{4} & \hb{4} & \hb{2} & \hb{0} & \hb{2} \\
VR exp. & \hb{2} & \hb{4} & \hb{2} & \hb{4} & \hb{2} & \hb{1} & \hb{0} & \hb{0} & \hb{2} & \hb{1} & \hb{2} & \hb{0} \\
\bottomrule
\end{tabular}
\par\smallskip
\begin{minipage}{\linewidth}\footnotesize
Degree, semester: B = bachelor, M = master, followed by the subject semester (e.g., M4 = master, 4th semester). Prog.\ years: years of programming experience. Skill: self-assessed programming/debugging skill (1--5). Teaching and VR experience: \hb{0}~none, \hb{1}~tried once or twice (VR only), \hb{2}~occasional, \hb{4}~regular.
\end{minipage}
\end{table}

\subsubsection{Protocol}
Data collection was structured as follows:
\begin{enumerate}[leftmargin=*]
\item \textbf{Introduction} (5 min): Participants completed a brief questionnaire on prior debugging and teaching experience and familiarity with VR (Tab.~\ref{tab:participants}). They then received a pre-briefing stating that there was no right or wrong way to proceed, that there was no time limit, and that some simulated learners may not immediately accept every suggestion.
\item \textbf{Three debugging scenarios with coupled think-aloud} (70 min): 
Each participant worked through the three scenarios (see Tab.~\ref{tab:personas}). We fully counterbalanced the scenario order across participants, with each of the six possible orders completed by exactly two participants. We recorded the participant and the simulated learner in the VR classroom and immediately used this recording for video-supported cued retrospective think-aloud (cRTA) after each scenario.
\item \textbf{Guideline interview} (15 min): 
(a) an open elicitation of the diagnostic-interventive repertoire without content prompting, then 
(b) the card-sorting task in three rounds, and 
(c) a block of questions on how the simulation was experienced.
We recorded the audio during the interview.
\end{enumerate}

\subsubsection{Cued Retrospective Think-Aloud Protocol}
%The cued retrospective think-aloud protocol (cRTA) is an approach for accessing thought processes \cite{konrad_lautes_2010, whalley_think-aloud_2023, van_gog_uncovering_2005, bruun_you_2021}. 
Following each scenario, we conducted a video-cued retrospective think-aloud (cRTA) \cite{konrad_lautes_2010, whalley_think-aloud_2023, van_gog_uncovering_2005, bruun_you_2021} to elicit and make explicit participants' internal cognitive processes. Following a stimulated-recall (SR) approach \cite{zhai_systematic_2024}, participants reviewed their scenario video and paused it whenever they wanted to verbalize their thoughts. To avoid suggestive effects, the interviewer used a fixed pool of seven non-leading prompts (e.g., ``What went through your mind?'', ``What did you want to find out at this point?''), and only when participants did not verbalize at a relevant position \cite{leighton_freedom_2024}. 

\subsubsection{Semi-Structured Interviews and Card-Supported Self-Report} \label{Methodology/Interviews}

\begin{figure}[t]
    \centering
    \includegraphics[width=1\linewidth]{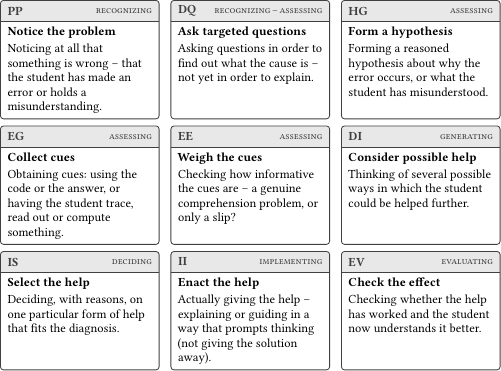}
    \caption{Nine sorting cards used in the interviews}
    \label{fig:sorting-cards}
\end{figure}

After completing all three scenarios, the first author conducted semi-structured interviews.
% Cardgame
To address knowledge across spontaneously recallable actions, we added a card-supported self-report (repeated single criterion sort) \cite{rugg_sorting_2005}, in which participants were asked to sort nine cards (see \autoref{fig:sorting-cards}) based on the nine categories of diagnostic-interventive activity we adapted from related work \cite{fischer_scientific_2014, hennig_entwicklung_2023} (see \autoref{tab:deductive-categories}). 
Each participant sorted the cards (see \autoref{fig:sorting-cards}) in three consecutive rounds, each with different criteria:
\begin{enumerate}[leftmargin=*]
    \item We asked them to place the cards they \emph{know} on the right and the cards they did not know on the left (\emph{familiarity}).
    \item Then we asked them to place the same cards in three areas: whether they did (a) not, (b) partly, or (c) definitely \emph{used} the diagnostic-interventive activities (\emph{reported use}).
    \item We presented only the cards for the diagnostic-interventive activities they reported as not or only partly used (2a and 2b). Participants were asked to place cards they \emph{would add} to their diagnostic-interventive repertoire for the future (\emph{desired use}).
\end{enumerate}

% Interview
Second, we asked them open questions based on a fixed question catalog \cite{doring_forschungsmethoden_2016} about their experience in the simulation (e.g., ``Were there technical obstacles?'') and the perceived realism (e.g., ``How credible was the students' behavior?'').

The prompts, questionnaire, think-aloud instruction, cards, and questions are available in our supplementary data repository \cite{data.2026}.

\begin{table}[t]
\footnotesize
\centering
\caption{The nine deductive categories of diagnostic-interventive activity}
\label{tab:deductive-categories}
\begin{tabular*}{\columnwidth}{@{}l@{\extracolsep{\fill}}r@{}}
\toprule
\textbf{Category} (the participant\ldots) & \textbf{Phase} \\
\midrule
\textbf{\dg{PP}}$^\dagger$ Problem perception & \emph{Recognizing} \\
\multicolumn{2}{@{\hspace{1em}}p{\dimexpr\columnwidth-1em\relax}@{}}{Recognizes that the learner has a problem or a misconception.} \\
\addlinespace[2pt]
\textbf{\dg{DQ}} Diagnostic questioning & \emph{Recognizing / assessing} \\
\multicolumn{2}{@{\hspace{1em}}p{\dimexpr\columnwidth-1em\relax}@{}}{Asks questions to learn more about the problem and the learner's convictions.} \\
\addlinespace[2pt]
\textbf{\dg{HG}} Hypothesis generation & \emph{Assessing} \\
\multicolumn{2}{@{\hspace{1em}}p{\dimexpr\columnwidth-1em\relax}@{}}{Forms a hypothesis about the learner's state before evidence is available.} \\
\addlinespace[2pt]
\textbf{\dg{EG}}$^\dagger$ Evidence generation & \emph{Assessing} \\
\multicolumn{2}{@{\hspace{1em}}p{\dimexpr\columnwidth-1em\relax}@{}}{Uses concrete cues from the code, the output or an error message to obtain evidence.} \\
\addlinespace[2pt]
\textbf{\dg{EE}} Evidence evaluation & \emph{Assessing} \\
\multicolumn{2}{@{\hspace{1em}}p{\dimexpr\columnwidth-1em\relax}@{}}{Weighs the evidence obtained and separates symptoms from causes.} \\
\addlinespace[2pt]
\textbf{\dg{DI}} Designing alternatives & \emph{Generating} \\
\multicolumn{2}{@{\hspace{1em}}p{\dimexpr\columnwidth-1em\relax}@{}}{Develops one or more possible interventions without enacting them.} \\
\addlinespace[2pt]
\midrule
\textbf{\iv{IS}} Intervention selection & \emph{Deciding} \\
\multicolumn{2}{@{\hspace{1em}}p{\dimexpr\columnwidth-1em\relax}@{}}{Chooses a justified and fitting form of help.} \\
\addlinespace[2pt]
\textbf{\iv{II}} Intervention implementation & \emph{Implementing} \\
\multicolumn{2}{@{\hspace{1em}}p{\dimexpr\columnwidth-1em\relax}@{}}{Enacts the chosen help in a linguistically and didactically appropriate way.} \\
\addlinespace[2pt]
\textbf{\iv{EV}} Evaluation & \emph{Evaluating} \\
\multicolumn{2}{@{\hspace{1em}}p{\dimexpr\columnwidth-1em\relax}@{}}{Checks whether the learner responded to the help and understands the problem better.} \\
\addlinespace[2pt]
\bottomrule
\end{tabular*}
\par\smallskip
\begin{minipage}{\linewidth}\footnotesize
\dg{\kern2pt} diagnostic and \iv{\kern2pt} interventive activities. Derived by relating the epistemic-diagnostic activities of Fischer et al.\ \cite{fischer_scientific_2014} to the phases of the debugging process model \cite{hennig_entwicklung_2023}. Categories marked $\dagger$ were merged or dropped during coding.
\end{minipage}
\end{table}

\subsection{Data Analysis} \label{Methodology/Data Analysis}

\subsubsection{Data Preparation Procedure}\label{Methodology/Data Analysis/DataPreparation}
We transcribed all recordings. For each of the 12 pre-service CS teachers, the recordings comprised:
(1) Video and audio recordings of three debugging sessions, each consisting of:
(1a) a debugging scenario in the simulated classroom and
(1b) a cued retrospective think-aloud (cRTA).
(2) An audio recording of the final semi-structured interview.

Afterward, we imported the transcripts of the debugging scenario (1a) and the interviews (2) into MAXQDA \cite{kuckartz.2019}. We enriched the debugging-scenario transcript (1a) with related cued retrospective think-aloud transcripts (1b) by matching them to timestamps when participants stopped the video (used as a cue) and thought aloud. We labeled these added transcripts as cRTA. We also added changes in the Python code, compiler outputs, and errors based on the video material and labeled them accordingly.

\subsubsection{Observed Diagnostic-Interventive Activities (RQ1)} \label{Observed D-I Activitiews (RQ1)}
We analyzed the data in MAXQDA using a deductive-inductive qualitative content analysis. We deductively developed nine categories based on related work \citet{fischer_scientific_2014, hennig_entwicklung_2023} (see \autoref{tab:deductive-categories}).
In the conversation between the participant and the simulated student, we treated each participant turn as a coding unit. As context units, we used related cued retrospective think-aloud transcripts and changes in the Python code, compiler outputs, and errors (see Section~\ref{Methodology/Data Analysis/DataPreparation}). When needed, we used previous turns as context. Multiple labels per coding unit are possible.

The first author coded 25\% of the material (3 participants) inductively and added subcategories. We removed the deductive category \emph{problem perception} because we could not observe it. We still included it in the card-supported self-report. We merged the \emph{evidence generation} category into the \emph{diagnostic questioning} category because each diagnostic question included cues to gather new evidence.
We discussed the added subcategories and the decisions about merged and removed categories with the third author based on the material.
The first and third author then coded three scenarios together and reached consensus across multiple meetings to further refine the coding scheme for subcategories and coding rules. In many cases, it was not possible to differentiate between \emph{diagnostic questioning} and \emph{intervention implementation} (attention steering). Consider the question ``What is given back to us, what is returned?''. Whether a pre-service teacher uses this question to figure out diagnostically relevant information or to point a (simulated) student to an artifact (e.g., return statement), or both, can only be assumed from the observable thought processes (cRTA). 
While II, DQ, and EV were (partly) observable from the scenario recording, HG, EE, DI, and IS are internal processes that were mostly inferred from participants' retrospective verbalizations (cRTA).
To clarify our coding rules, we decided to make the category decision between II, DQ and EV (see \autoref{tab:deductive-categories}) without using cRTA as a context unit (cRTA was still used to decide between subcategories).

Next, the first and third author coded 25\% of the unseen material (3 participants) separately.
We conducted an inter-coder reliability test using MAXQDA \cite{kuckartz.2019}. We analyzed segment-level agreement and calculated the Kappa coefficient \cite{brennan.1981}. The analysis delivered a substantial \cite{landis.1977, kuckartz.2019} inter-coder reliability of $ \kappa_n = 0.74$.
Finally, the first author coded the remaining 75\% of the material.

In addition to absolute frequencies ($n$) of all categories and subcategories, we calculated three descriptive measures. The reach $R$ ($0$--$12$) gives the number of participants who used a category at least once, $S$ ($0$--$36$) the number of scenarios in which it was observed, and $V = S/R$ ($1$--$3$) indicates how broadly a category was distributed across an individual participant's three scenarios. A value of $V = 3$ therefore means that every participant who used the category used it in all three scenarios.
The full coding scheme is reported alongside the results in \autoref{tab:rq1-coding-scheme}.

\subsubsection{Sequential Analysis of Diagnostic-Interventive Activities (RQ2)}
To enable sequential analysis for RQ2, we assigned a turn number to each audio input from the participants during the debugging scenario. To further analyze the diagnostic-interventive course, we divided the material into five equally distributed parts.

\subsubsection{Self-report data (RQ3)}
For questionnaire and card-supported self-report data, we calculated descriptive statistics such as counts, mean (M), and standard deviation (SD).
To relate reported data to the enacted repertoire (RQ3), we compared both data sources by participant and category. We counted a category as \emph{enacted} if at least one coding occurred in at least one of the participant's three scenarios (binary per participant-category combination), and as \emph{reported} if the participant sorted the corresponding card as fully or partly used. We restricted the comparison to the seven categories of the coding scheme (84 combinations).

\section{Results} \label{Results}
To answer our research questions, we collected data from 12 pre-service CS teachers through recordings of debugging sessions with simulated students, cued retrospective think-aloud protocols, interviews, and a self-report about diagnostic-interventive activities.

\begin{table*}[t]
\caption{Coding scheme and distribution of the diagnostic-interventive activities enacted during the debugging conversations}
\label{tab:rq1-coding-scheme}
\footnotesize
\setlength{\tabcolsep}{4pt}
\newcommand{\topcode}[2]{\textbf{#1} & \multicolumn{2}{p{\dimexpr0.64\textwidth+2\tabcolsep\relax}}{#2}}
\begin{tabular}{@{}>{\raggedright\arraybackslash}p{0.13\textwidth} >{\raggedright\arraybackslash}p{0.3\textwidth} >{\raggedright\arraybackslash}p{0.36\textwidth} r@{\hskip 6pt} r@{\hskip 10pt} r@{\hskip 5pt} r@{\hskip 5pt} r@{}}
\toprule
 & & & \multicolumn{2}{c}{\textbf{Occurrences}} & \multicolumn{3}{c}{\textbf{Spread}} \\
\cmidrule(lr){4-5} \cmidrule(l){6-8}
\textbf{Category} & \textbf{Definition and Subcategory Counts in Brackets} & \textbf{Anchor Examples} & $n$ & \% & $R$ & $S$ & $V$ \\
\midrule
\topcode{\iv{II}}{\textbf{Intervention implementation} --- enacts a selected intervention towards the learner}
  & \textbf{460} & \textbf{45.6} & \textbf{12} & \textbf{36} & \textbf{3.00} \\
Attention steering & Points to an artifact without explanation: reference to an artifact or guiding question (91), comparison of two code artefacts (32), activation of prior knowledge (8). & ``OK, so we can see that there is an error in line twelve.''; ``Look inside the function --- what is given back to us, what is returned?'' & 131 & 28.5 & 12 & 34 & 2.83 \\
Content help & Gives a subject-matter explanation or develops the concept step by step. & ``If you want to assign a value, you have to do that with a single equals sign. That is called an assignment.'' & 122 & 26.5 & 12 & 32 & 2.67 \\
Feedback & Confirms (73) or corrects (36) a learner statement or a place in the code. & ``Yes, you are obviously on a good track already, because now at least the variable is known.'' & 109 & 23.7 & 12 & 30 & 2.50 \\
Prompt to act & Asks for a change to the code, either concretely (56) or exploratively (42). & ``First correct the equals-equals in line 3 to a single equals, okay?''; ``Yes, but feel free to try it out the way you mean it.'' & 98 & 21.3 & 12 & 33 & 2.75 \\
\midrule
\topcode{\dg{DQ}}{\textbf{Diagnostic questioning} --- obtains diagnostically relevant information by asking and analyzing}
  & \textbf{224} & \textbf{22.2} & \textbf{12} & \textbf{36} & \textbf{3.00} \\
Specialized question & Intention behind a code artifact (60), decontextualized concept knowledge (56), or the output (24). & ``Is a variable that we set inside a function still visible outside it?'' & 140 & 62.5 & 12 & 33 & 2.75 \\
General question & What (20), where (19), or why (10) an error occurs. & ``What might be wrong here?'' & 49 & 21.9 & 12 & 24 & 2.00 \\
Open beginning & Asks for the current state of work (24) or for the understanding of the task (11). & ``Hello Anton, please explain your task to me and what you have programmed so far.'' & 35 & 15.6 & 11 & 28 & 2.55 \\
\midrule
\topcode{\dg{EE}}{\textbf{Evidence evaluation} --- assesses the diagnostic evidence obtained}
  & \textbf{129} & \textbf{12.8} & \textbf{12} & \textbf{35} & \textbf{2.92} \\
Problem (partly) understood & Judges that the learner has grasped at least part of the problem. & ``He actually did name the right order, but he could not quite get to applying it.'' & 69 & 53.5 & 12 & 29 & 2.42 \\
Comprehension deficit & Identifies a gap in the learner's understanding. & ``This supported my thinking that she does not know the difference between one or two equals signs.`` & 53 & 41.1 & 12 & 26 & 2.17 \\
Evidence not sufficient & Concludes that the information gathered so far does not yet allow a judgment. & ``And with what she said I noticed, that this might be an error but I did not know. So I did keep on going deeper here.`` & 7 & 5.4 & 4 & 5 & 1.25 \\
\midrule
\topcode{\iv{IS}}{\textbf{Intervention selection} --- selects a suitable intervention from possible alternatives}
  & \textbf{123} & \textbf{12.2} & \textbf{12} & \textbf{35} & \textbf{2.92} \\
Specifying & Decides to become more concrete, up to disclosing the solution. & ``I am changing the strategy, I am not going through it line by line any more, because that probably would not get him anywhere.'' & 38 & 30.9 & 12 & 26 & 2.17 \\
Restraint & Decides not to give the solution and to leave the learner room to work. & ``I did not want to already tell him the solution is 2. I wanted him to get there by himself.`` & 34 & 27.6 & 12 & 25 & 2.08 \\
Picking up a student's suggestion & Decides to take up and deepen a previous learner statement. & ``Here I was thinking: Hey that is good, lets try your idea.`` & 28 & 22.8 & 10 & 18 & 1.80 \\
Sequencing & Decides to proceed in small steps. & ``Okay here I saw that we need to do the if-statement first and then else, because she likes to do it step by step.`` & 8 & 6.5 & 7 & 7 & 1.00 \\
Other & Changes tactic in a way not covered by other codes. & ``I need to change and do an example.`` & 15 & 12.2 & 7 & 11 & 1.57 \\
\midrule
\topcode{\iv{EV}}{\textbf{Evaluation} --- checks the effect of an intervention that was carried out}
  & \textbf{52} & \textbf{5.2} & \textbf{10} & \textbf{18} & \textbf{1.80} \\
Learning check & Securing summary (12), closed comprehension check (11), open recapitulation (7), self-check against the task (6), transfer to the rule (3). & ``But do you understand now what the problem was there?'' & 39 & 75.0 & 10 & 17 & 1.70 \\
Effect judgment & Judges whether a learning gain was (partly) achieved (10) or not (3). & ``I think he only got here randomly and did not get the meaning.`` & 13 & 25.0 & 7 & 10 & 1.43 \\
\midrule
\topcode{\dg{HG}}{\textbf{Hypothesis generation} --- forms hypotheses about the state of the learner}
  & \textbf{11} & \textbf{1.1} & \textbf{7} & \textbf{11} & \textbf{1.57} \\
Hypothesis about misconception & Forms a hypothesis about a misconception when looking at the program code & ``I was thinking that maybe he doesn't even realize, what a global variable is in that sense`` & 7 & 63.6 & 6 & 7 & 1.17 \\
Hypothesis about the character/persona & Makes assumptions about character, motivation or behavior & ``So I do not know if this was a failure in the program or if he was just stupid. Or maybe he is designed to be like that`` & 4 & 36.4 & 3 & 4 & 1.33 \\
\midrule
\topcode{\dg{DI}}{\textbf{Designing alternatives} --- develops possible interventions or forms of help}
  & \textbf{10} & \textbf{1.0} & \textbf{7} & \textbf{7} & \textbf{1.00} \\
\bottomrule
\end{tabular}
  \par\smallskip
  \begin{minipage}{\linewidth}\footnotesize
\dg{\kern2pt} diagnostic activities: 374 codings (37.1\%); 
\iv{\kern2pt} interventive activities: 635 codings (62.9\%).
$R$ = participants who enacted it at least once. $S$ = scenarios in which it occurred (of 36). 
$V = S/R$. Subcategory percentages are relative to their parent category counts.
Multiple codings per coding unit are possible.
  \end{minipage}
\end{table*}

\subsection{Enacted Activities (RQ1)} \label{sec: Results: Activities}
We investigated the enacted diagnostic and interventive activities of pre-service computer science teachers during debugging conversations with simulated students (RQ1). For this, we collected recordings and cued retrospective think-aloud protocols of 12 pre-service CS teachers during three debugging scenarios (36 total). We analyzed the data using qualitative content analysis \cite{kuckartz.2019}, counting occurrences (1009 activity labels in total) and calculating activity distributions. Grouped according to the process model (\autoref{tab:deductive-categories}), 37.1\% of all codings (374) fell on the diagnostic activities DQ, HG, EE, and DI, and 62.9\% (635) on the interventive activities IS, II, and EV.
In the following sections, we describe the results (see \autoref{tab:rq1-coding-scheme}) for each category and its subcategories.

% II
\emph{Intervention implementation} (II) accounted for 45.6\% (460/1009) of all coded activities and occurred in all 36 scenarios. All twelve participants used each of its four subcategories at least once.
\emph{Attention steering} was the most frequent subcategory (28.5\%, 131 of 460), appearing most often as references to an artifact or guiding questions (69.5\%, 91 of 131), such as ``... what is returned?''.
\emph{Content help} (e.g., subject-matter explanations) accounted for 26.5\% (122/460) of \emph{Intervention implementation}.
\emph{Feedback} (73 confirmations and 36 corrections) accounted for 23.7\% (109/460), and \emph{Prompt to act} for 21.3\% (98/460). \emph{Prompt to act} included instructions for specific edits (57.1\%, 56/98) and invitations to try out an idea (42.9\%, 42/98).

% DQ
\emph{Diagnostic questioning} (DQ) accounted for 22.2\% (224/1009) of all coded activities and also occurred in all 36 scenarios.
\emph{Specialized question} was the most frequent subcategory (62.5\%, 140 of 224), targeting the intention behind a code artifact (60 codings), decontextualized concept knowledge (56), or the output (24).
For example, one participant asked: ``Is a variable that we set inside a function still visible outside it?''
\emph{General question} (21.9\%, 49 of 224) asked what the error was (20 codings), where it occurred (19), or why it occurred (10), e.g., ``What might be wrong here?''
\emph{Open beginning} (15.6\%, 35 of 224) invited the learner to describe the current state of work or their understanding of the task, e.g., ``Hello Anton, please explain your task to me and what you have programmed so far.''

% EE
\emph{Evidence evaluation} (EE) accounted for 12.8\% (129/1009) of all coded activities and appeared in all twelve participants' retrospective accounts across 35 of the 36 scenarios.
\emph{Problem (partly) understood} (53.5\%, 69 of 129) captured judgments of at least partial understanding, such as ``He actually did name the right order, but he could not quite get to applying it.''
\emph{Comprehension deficit} (e.g., a gap in understanding the difference between assignment and comparison) accounted for 41.1\% (53/129).
\emph{Evidence not sufficient} (5.4\%, 7 of 129) captured judgments that the available information did not yet support a conclusion. 

% IS
\emph{Intervention selection} (IS) accounted for 12.2\% (123/1009) of all coded activities and appeared in all twelve participants' retrospective accounts across 35 of the 36 scenarios.
\emph{Specifying} was the most frequent subcategory (30.9\%, 38 of 123), describing decisions to make the help more concrete, up to disclosing the solution.
\emph{Restraint} (27.6\%, 34 of 123) described decisions to withhold the solution, such as ``I wanted him to get there by himself.''
Both subcategories appeared in all twelve participants' accounts.
\emph{Picking up a student's suggestion} (e.g., deciding to try the learner's idea) accounted for 22.8\% (28/123) and appeared in ten participants' accounts.
\emph{Sequencing} (e.g., deciding to address the \texttt{if} branch before the \texttt{else} branch) accounted for 6.5\% (8/123).
\emph{Other} (12.2\%, 15 of 123) captured decisions to change tactics that did not fit these subcategories.

% EV
\emph{Evaluation} (EV) accounted for 5.2\% (52/1009) of all coded activities and occurred for ten participants in 50\% of the 36 scenarios.
\emph{Learning check} (75.0\%, 39 of 52) captured the following activities (for ten participants in 17 scenarios):
securing summaries (12 codings), closed comprehension checks (11), open recapitulations (7), self-checks against the task (6), and transfer to the rule (3).
A closed comprehension check, for example, was ``But do you understand now what the problem was there?''
\emph{Effect judgment} (25.0\%, 13 of 52) captured retrospective judgments of at least partial learning gain (76.9\%, 10/13) or no learning gain (23.1\%, 3/13), e.g., ``I think he only got here randomly and did not get the meaning.''

\begin{figure}[t]
\centering
\includegraphics{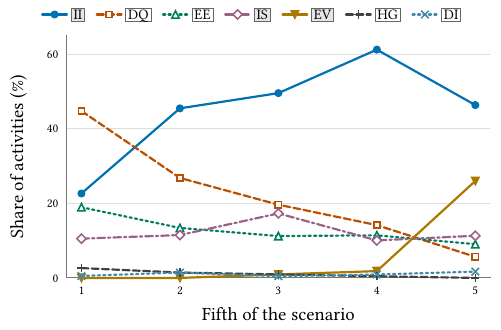}
\caption{Shares of all seven activities by scenario fifth
($n = 190, 209, 214, 219, 177$ codings).}
\label{fig:rq2}
\end{figure}

% HG
\emph{Hypothesis generation} (HG) accounted for 1.1\% (11/1009) of all coded activities.
\emph{Hypothesis about misconception} (63.6\%, 7 of 11) concerned possible misconceptions and appeared in six participants' accounts.
\emph{Hypothesis about the character/persona} (36.4\%, 4 of 11) concerned assumptions about character, motivation, or behavior and appeared in three participants' accounts.

% DI
\emph{Designing alternatives} (DI), which covered developing possible interventions without enacting them, accounted for 1.0\% (10/1009) of all coded activities and appeared in seven participants' retrospective accounts across seven scenarios.
For each of these seven participants, \emph{Designing alternatives} occurred in only one of their three scenarios.
 
\subsection{The Course of the Diagnostic-interventive Process (RQ2)} \label{RQ2 course diagnostic}
To examine how the diagnostic-interventive process unfolded (RQ2), we compared the activities' relative positions within each scenario (0 = start, 1 = end) and their distributions across five equal parts of the scenario timeline.
Figure~\ref{fig:rq2} shows the distribution of the seven categories of our coding scheme (see \autoref{tab:rq1-coding-scheme}) across the scenario timeline. 
The share of \emph{Diagnostic questioning} (DQ) declined from 45.0\% in the first fifth to 5.6\% in the final fifth. 
\emph{Intervention implementation} (II) increased from 22.5\% in the first fifth to a peak of 61.2\% in the fourth fifth, before declining to 46.3\% in the final fifth. \emph{Evidence evaluation} declined more moderately, while \emph{Intervention selection} occurred throughout. \emph{Evaluation} was absent from the first two fifths and accounted for 26.0\% of activities in the final fifth. 
In 35 of the 36 scenarios, the first coded activity was a diagnostic question and in 28 of them an \emph{Open beginning}. A \emph{Learning check} occurred in 17 scenarios. In 16 of these, no diagnostic question followed the first learning check. In the other half (19/36) of scenarios, participants ended the session with an intervention.

\begin{figure}[t]
\centering
\includegraphics{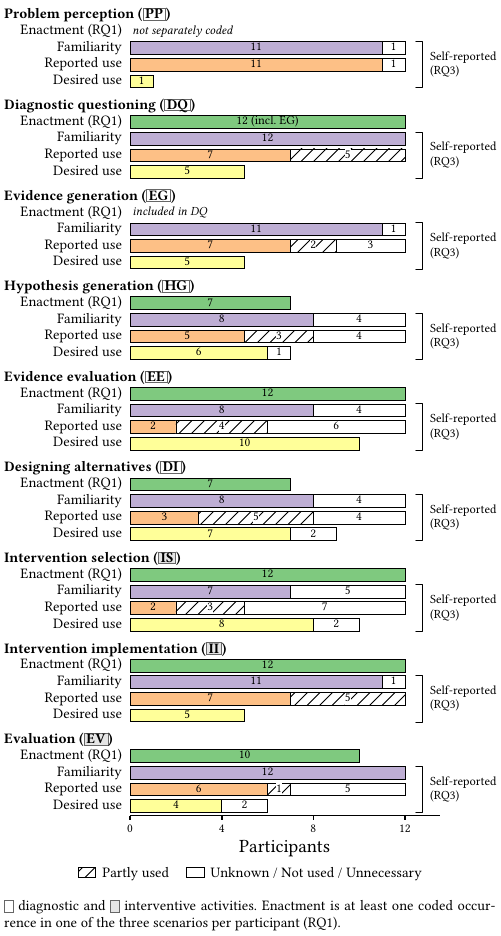}
\caption{Enactment and self-reported activities ($N=12$).}
\label{fig:rq3}
\end{figure}

\subsection{Reported and Enacted Repertoire (RQ3)} \label{sec: Results: Repertoire}
To address RQ3, we examined how participants' reported diagnostic-interventive repertoire related to their enactment of these activities. After completing three debugging scenarios, all twelve participants took part in interviews with a nine-card sorting task covering \emph{familiarity}, \emph{reported use}, and \emph{desired use}. Figure~\ref{fig:rq3} presents the card-sort responses alongside coded enactment (RQ1).
Across the seven categories aligned with our coding scheme for the 36 debugging scenarios (RQ1), coded \emph{enactment} covered 85.7\% of participant-category combinations (72/84). 
During the interviews, participants reported 
\emph{familiarity} in 81.5\% of cases across the nine cards (88/108), compared with 
72.2\% for full or partial \emph{reported use} (78/108). 
They selected \emph{desired use} in 87.9\% of cases (51/58), covering only activities reported as partly used or not used.

\emph{Familiarity} varied across cards and participants. All twelve participants knew \emph{Diagnostic questioning} and \emph{Evaluation}, and eleven knew \emph{Problem perception}, \emph{Evidence generation}, and \emph{Intervention implementation}. \emph{Intervention selection} was unfamiliar to five participants, and \emph{Hypothesis generation}, \emph{Evidence evaluation}, and \emph{Designing alternatives} to four each. 
Six participants knew all nine cards. Familiarity did not predict reported use: seven of 20 unknown cards were sorted as fully (3) or partly used (4) in the second round.

In the second round, participants sorted 50 cards as fully used, 28 as partly used, and 30 as not used. Full use was most frequent for \emph{Problem perception} (11) and for \emph{Diagnostic questioning}, \emph{Evidence generation}, and \emph{Intervention implementation} (7 each). 
\emph{Diagnostic questioning} and \emph{Intervention implementation} were the only activities that all participants sorted as (partly) used. Only two participants each reported full use of \emph{Evidence evaluation} and \emph{Intervention selection}. One participant reported full use of all nine activities.

The third round focused on the 58 activities participants had not used or had only partly used in the second round. We asked the participants, which ones they would like to add to their future diagnostic-interventive repertoire. In 87.9\%  (51/58) cases, the answer was yes. 
All ten participants who had not fully used \emph{Evidence evaluation} wanted to add it, as did 
eight of the ten for \emph{Intervention selection}, 
seven of nine for \emph{Designing alternatives}, and 
six of seven for \emph{Hypothesis generation}. 
Five participants who had not used or only partly used
\emph{Diagnostic questioning}, 
\emph{Evidence generation}, and 
\emph{Intervention implementation}, wanted to add them to their future repertoire. The same applied to 
\emph{Problem perception} for the single participant concerned. 
\emph{Evaluation} received the least interest: four of the six participants who had not fully used it wanted to add it.

\section{Discussion} \label{Discussion}
Participants used many forms of intervention. All twelve used each of the four forms of \emph{Intervention implementation}. They decided both to make help more specific and to hold back the solution (\autoref{tab:rq1-coding-scheme}). Attention steering was the largest subcategory, and restraint was the second most frequent selection decision. The help was therefore graded. Teachers in vignette-based studies also proposed help at different levels \cite{wachter_analyzing_2025}, and experts in the feedback study of \citet{lohr_ignore_2025} often used guiding questions and reflective elements. Our study adds that pre-service teachers enact these forms in a conversation with a (simulated) learner that can respond.

The diagnostic activities were distributed differently. \emph{Diagnostic questioning} occurred in every scenario. \emph{Hypothesis generation} and \emph{Designing alternatives} were rare: together they accounted for 21 of the 1009 codings. All participants enacted \emph{Evidence evaluation}, but only four participants (7 of 129 codings) stated that the evidence was not yet sufficient. Participants also asked 56 decontextualized questions about concept knowledge. This shows that they looked for information about the learner's understanding. Whether they interpreted the answers correctly remains open. \citet{wachter_diagnosequalitat_2025} also found that pre-service teachers rarely named the missing conceptual knowledge in written diagnoses.
The low number of participants \emph{designing alternatives} may also reflect the environment. Participants could not sketch or write, and they may not have thought aloud about options that were not available (\autoref{Threats to Validity}). \citet{heitzmann_facilitating_2019} note that activity counts alone do not indicate diagnostic quality.

Our participants (pre-service CS teachers) did not go through the full cycle described by \citet{hennig_entwicklung_2023}.
In 35 of 36 conversations, the interaction began with a diagnostic question, mostly an open question about the task and the current state, but \emph{Evaluation} was absent from half of the scenarios. After a learning check, participants returned to a diagnostic question in only one of 17 scenarios. In the other cases, they ended the conversation or continued with further learning checks or further help. They also preferred to summarize the result themselves (12 codings) instead of letting the learner recapitulate it (7 codings). In 19 of 36 scenarios, participants did not check whether the learner had understood the problem.
The participants self-reported familiarity (81.5\% of participant-category combinations) with many of the diagnostic-interventive activities and wanted to add most (87.9\%) of the ones they did not use to their repertoire for the future (RQ3).

We compared reported use of diagnostic-interventive activities (RQ3) with coded enactment (RQ1) for the seven categories considered for RQ1. We coded enactment in 72/84 (85.7\%) and participants' self-reported full or partial use in 58/84 (69.0\%) of participant-category combinations.
This discrepancy is between enactment reconstructed from conversations and cRTA and participants' explicit self-description and not evidence about the relative size of ePCK and pPCK. The card sort captures what participants can explicitly report about their own use, whereas the RCM understands ePCK as a subset of pPCK \cite{carlson2019}, which also comprises tacit knowledge \cite{alonzo2019}. Among others, the following hypothesis may explain this. (1) \citet{educsci13030261} argue that in-service teachers build knowledge from ePCK by discovering new techniques in their everyday teaching, and that ePCK becomes pPCK once they reflect on it. If this also applies to pre-service teachers with teaching experience, the 10 of 12 participants with occasional or regular teaching experience (e.g., as a part-time teacher) may enact activities they have not yet reflected on and cannot yet name. (2) The card sort is a single retrospective report after three scenarios. Even shortly after an activity, people cannot fully recall what they were thinking \cite{alonzo2019}, so part of the enacted repertoire may not have been retrievable.

\section{Threats to Validity} \label{Threats to Validity}
We note the following limitations for this study. Because we analyzed internal activities, the access to this data was only possible through retrospective verbalizations. Participants may have considered individual thoughts irrelevant or may not have been able to retrieve them, so the frequencies of these categories are plausibly lower bounds rather than exact counts. The share of interventive activities is also sensitive to the coding rule that separates diagnostic questions from attention steering: counting the 91 references to artifacts or guiding questions as diagnostic questioning would shift the split from 37.1\% versus 62.9\% to at most 46.1\% versus 53.9\%.

The RQ3 comparison uses different measures. The EE, IS, HG, and DI categories were coded mainly from cRTA verbalizations and are therefore themselves retrospective reconstructions.

The simulation is part of the instrument and may constrain the observed behavior. We therefore asked participants whether the GenAI students had prevented an intended action. Ten of the twelve stated that no intended activity had been impossible. One participant wanted to give less away while the GenAI required more specific instructions to proceed, and one reported that the GenAI students recognized their own defects too readily, which interfered with a conventional debugging procedure. All twelve participants rated the tasks and initial student solutions as realistic and the operation of the simulation as unproblematic. Nine reported medium to strong immersion. 
Seven participants named the lack of an interaction and visualization surface, e.g., a board to sketch on, as the environment's main limitation. The near-absence of alternative designs may therefore be partly a property of the environment rather than the participants.

The simulation also realizes a one-to-one conversation without time pressure, parallel demands or classroom management. 
Moreover, the behavior of an LLM-based persona is non-deterministic, so the stimulus should be comparable across participants but not identical. 
At the same time, the three specific personas may have led to specific interventions (e.g., by being stubborn).

\section{Conclusions} \label{Conclusions}
In this study, we developed a VR simulation in which 12 participants (pre-service CS teachers) interacted and talked to GenAI-simulated students in three debugging scenarios each. Simulated students can answer, edit, and run code using the OpenAI Realtime API.
To answer our research questions, we analyzed participant recordings from the scenarios, cued retrospective think-aloud protocols, and interview data. We analyzed the data with qualitative content analysis and achieved substantial inter-coder agreement. 

We asked which diagnostic and interventive activities pre-service CS teachers enact in debugging conversations (RQ1). All seven activity categories occurred, but the enacted repertoire is predominantly interventive: 62.9\% of the 1009 codings fell on interventive activities, and intervention implementation alone accounted for 45.6\%. 
The interventions were graded, with attention steering as the largest sub-code (131 of 460 intervention implementations, 45.6\%) and deliberate restraint (34 of 123 intervention selections, 27.6\%) as the second largest selection decision.

Our findings about the diagnostic-interventive process sequence over a conversation (RQ2) show that 35 of 36 conversations began with a diagnostic question. Over the course of a session, the share of diagnostic questioning falls from 45.0\% to 5.6\% while intervention implementation rises to a peak of 61.2\%. Evaluation occurs almost exclusively at the end and is absent in half of the scenarios, which end without any check of the intervention's effect.

With RQ3, we examined how the diagnostic-interventive repertoire that pre-service teachers report relates to the one they enact. Coded enactment covered 85.7\% (72/84) of the participant-category combinations, whereas participants reported full or partial use for 69.0\% (58/84). Participants (self-)reported familiarity with 81.5\% (88/108) of the activities and full or partial use of 72.2\% (78/108). Of the activities they had not used or only partly used, they wanted to add 87.9\% (51/58) to their future diagnostic-interventive repertoire.

Our findings have implications for teacher education. Pre-service teachers wanted to add most of the activities they had not used, which indicates a need to address and train diagnostic-interventive activities explicitly. The simulation made that need visible for educators and learners and may support repeated training in the future. 
Future work should (1) test whether addressing the diagnostic categories before the simulation changes the quality of the enacted process and participants' awareness of it, (2) vary debugging scenarios along the ECDM dimensions \cite{rehor.2026} to examine how scenario characteristics shape the enacted activities, (3) examine CS-specific aspects of the enacted activities, such as tracing, and (4) assess pPCK alongside the simulation to relate it to the enacted CS-PCK.

\bibliographystyle{ACM-Reference-Format}
\bibliography{bib}